\documentclass[journal]{IEEEtran}

\usepackage{amsmath,amsfonts}
\usepackage{array}
\usepackage{textcomp}
\usepackage{stfloats}
\usepackage{url}
\usepackage{graphicx}
\usepackage{MnSymbol}
\usepackage{color}
\usepackage{comment}
\usepackage{acronym}
\usepackage{empheq}
\usepackage{enumitem}
\usepackage{cite}
\usepackage{relsize}

\newcommand{\bs}[1]{\boldsymbol{#1}}
\newcommand{\x}{\bs{x}}

\newcommand{\f}{\bs{f}}

\newcommand{\panel}[1]{%
  \begin{minipage}[t]{0.5\linewidth}\centering
    \includegraphics[width=0.89\linewidth]{#1}%
  \end{minipage}}
\newcommand{\pairfig}[2]{\panel{#1}\hfill\panel{#2}}

\acrodef{ness}[NESS]{non-equilibrium steady state}
\acrodef{sdaes}[SDAEs]{stochastic differential-algebraic equations}
\acrodef{pss}[PSS]{power system stabilizer}
\acrodef{sssa}[SSSA]{small-signal stability analysis}

\begin{document}
\bstctlcite{IEEEexample:BSTcontrol}

\title{Power Systems as Non-equilibrium Systems}

\author{Nikolaos Sofos,~\IEEEmembership{Student Member,~IEEE,} and Federico Milano,~\IEEEmembership{Fellow,~IEEE}%
\thanks{N.~Sofos and F.~Milano are with the School of Electrical and Electronic Engineering, University College Dublin, Dublin, D04V1W8, Ireland.}%
\thanks{E-mails: nikolaos.sofos1@ucdconnect.ie, federico.milano@ucd.ie}%
\thanks{This work was partially supported by the Environmental Protection Agency (EPA) by funding N.~Sofos through project Enhance Climate Adaptation and Extreme Weather Resilience of Highly Renewable Penetrated Irish Electricity Network (CRIE), Grant No.~2024-CE-1266.}%
\vspace{-4mm}
}

\maketitle

\begin{abstract}
  This letter proposes a non-equilibrium thermodynamic framework for power system stability that generalizes classical point-wise Lyapunov stability to bounded, statistically stationary dynamics.  We define statistical equilibrium as the expected state vector with respect to an ergodic invariant measure supported on a bounded attracting set, and characterize statistical stability via trajectory boundedness, set attractivity, and compliance with operational limits.  This formulation properly classifies systems as statistically stable even when they are Lyapunov unstable yet settle onto low-amplitude limit cycles or chaotic attractors, while also capturing stationary fluctuations driven by stochastic processes.  Leveraging Prigogine's entropy production framework, expected active power losses serve as a macroscopic indicator of the system's relaxation back to statistical equilibrium after a disturbance.  The framework is illustrated using modified IEEE 14-bus benchmark cases.
\end{abstract}


\vspace{-2mm}

\section{Introduction}
\label{sec:intro}

Power system stability is traditionally defined as the ability of an electric power system to regain an operating equilibrium after being subjected to a physical disturbance, with most system variables bounded so that practically the entire system remains intact \cite{kundur2004definition}.  In \cite{kundur2004definition}, ``equilibrium'' is intended in the sense of Lyapunov, namely as a static operating point where all state time derivatives vanish.  In reality, however, power systems never rest at a mathematical equilibrium point, even under stationary conditions, due to continuous stochastic variations in loads and renewable generation.  Moreover, even in deterministic models, losing local fixed-point stability does not imply operational collapse: trajectories may settle onto bounded limit cycles \cite{abed1984nonlinear} or chaotic attractors \cite{chiang1993chaos}.  Provided these fluctuations remain sufficiently small and within operational limits, grid functionality is preserved.

To reconcile stability theory with real-world grid behavior, this letter shifts the foundational concept of stability from point-wise asymptotic convergence (Lyapunov) to trajectory boundedness (Lagrange) \cite{bhatia1970stability}, combined with concepts from \textit{non-equilibrium thermodynamics}.  In the linear regime and under time-independent boundary conditions, open dissipative systems settle into stationary states of minimum entropy production \cite{prigogine1945moderation, prigogine1967introduction}, a framework extended to nonlinear regimes by Glansdorff and Prigogine \cite{glansdorff1971thermodynamic} and adapted to electrical networks by Landauer \cite{landauer1975stability}.

Building on these foundations, we introduce the rigorous definitions of \textit{statistical equilibrium} and \textit{statistical stability} that recover classical asymptotic stability as a special case while accommodating limit cycles, chaos, and stochastic fluctuations.  The practical relevance of the framework is demonstrated on benchmark cases where statistical stability diverges from classical eigenvalue-based small-signal stability.

\section{Power System Model}
\label{sec:framework}
 
\subsection{Stationarity as a Non-equilibrium Steady State}

Power system dynamics subject to stochastic disturbances can be modeled as implicit \ac{sdaes} \cite{Adeen:2023}:
\begin{equation}
  \label{eq:sdae}
  \begin{aligned}
  \bs{0} &= \f(\x', \x, \bs{\eta}, t) , \\
  d\bs{\eta} &= \bs{a} (\bs{\eta}) dt + \bs{b} (\bs{\eta}) d\bs{L},
  \end{aligned}
\end{equation}
where $\x \in \mathbb{R}^n$ is the vector of differential and algebraic variables; $\bs{\eta} \in \mathbb{R}^m$ is the vector of stochastic processes; $\f: \mathbb{R}^{2n + m + 1} \to \mathbb{R}^n$ defines the deterministic system equations; $\bs{a} \in \mathbb{R}^m$ and $\bs{b} \in \mathbb{R}^{m \times l}$ are the drift and diffusion terms; $\bs{L} \in \mathbb{R}^l$ is a vector of $l$-dimensional L\'evy processes; and $t \in \mathbb{R}^+$ is time.  The implicit formulation \eqref{eq:sdae} naturally embeds algebraic constraints by setting the corresponding entries of $\x'$ to zero \cite{Brenan1996}, restricting consistent trajectories to an algebraic manifold $\mathcal{M} \subset \mathbb{R}^n$ (assumed index-1 without impasse points).

A stochastic system of the form \eqref{eq:sdae} can never rest at a Lyapunov equilibrium ($\x' = \bs{0}$).  It can, however, attain statistical stationarity if $\bs{\eta}$ is stationary with bounded variance.\footnote{Unbounded stochastic processes (e.g., Gaussian diffusions) almost surely exit any bounded set in finite time.  Because physical load and generation fluctuations are bounded, one may model $\bs{\eta}$ via bounded processes (e.g., reflected Ornstein--Uhlenbeck processes) or assess high-probability confinement as detailed in Section~\ref{sec:stat_stab}.}

In the absence of stochastic processes, \eqref{eq:sdae} reduces to the deterministic implicit differential-algebraic system:
\begin{equation}
  \label{eq:dae}
  \bs{0} = \f(\x', \x, t) \, .
\end{equation}
In autonomous steady-state conditions, an operating point $\x_e \in \mathcal{M}$ satisfying
\begin{equation}
  \label{eq:dae_eq}
  \bs{0} = \f(\bs{0},\x_e) \, ,
\end{equation}
is an equilibrium point in the sense of Lyapunov.  Thermodynamically, however, $\x_e$ is a \textit{\ac{ness}}: energy flows continuously from prime movers to loads, with part of it irreversibly dissipated as heat \cite{prigogine1967introduction}.  Similarly, stable limit cycles and strange attractors in \eqref{eq:dae} are \acp{ness} that are non-equilibria in the Lyapunov sense ($\x' \ne \bs{0}$).

\subsection{Stability as Boundedness: Lagrange Stability}
 
Let $\phi(t, \x_0)$ denote the consistent trajectory of autonomous \eqref{eq:dae} starting at $\x_0 = \x(0) \in \mathcal{M}$, and $\gamma^+(\x_0) = \{\phi(t, \x_0) : t \geq 0\}$ its positive semi-orbit.  Following \cite{bhatia1970stability}, $\x_0$ is \textit{positively Lagrange stable} if the closure of $\gamma^+(\x_0)$ is compact, which in $\mathbb{R}^n$ is equivalent to $\phi(t, \x_0)$ remaining bounded for all $t \geq 0$.  Unlike Lyapunov stability, which is a local property of a fixed point $\x_e$, Lagrange stability is a global property of trajectories: it requires the state never to escape to infinity, without requiring convergence to a single point.  Every positively Lagrange stable trajectory approaches its positive limit set $\mathcal{A} = \Lambda^+(\x_0) \subseteq \mathcal{M}$, which is non-empty, compact, connected, and invariant \cite{bhatia1970stability}.

Eigenvalue of the linearized system at $\x_e$ with positive real part proves that $\x_e$ is Lyapunov unstable, yet trajectories departing $\x_e$ remain Lagrange stable if they converge to a bounded attractor $\mathcal{A}$ (such as a limit cycle or chaotic attractor).

\subsection{Statistical Equilibrium and Stability}
\label{sec:stat_stab}

Although a Lagrange stable trajectory need not settle to a constant vector, a time-invariant equilibrium descriptor is recovered statistically.  For a continuous observable $h(\x)$ (e.g., a bus voltage), its infinite-horizon time average is:
\begin{equation}
  \label{eq:avg}
  \langle h \rangle = \lim_{T \rightarrow \infty} \frac{1}{T} \int_{0}^{T} h(\x(s)) \, ds \, .
\end{equation}
Drawing on ergodic theory and statistical mechanics \cite{eckmann1985ergodic}, when a trajectory settles onto an attractor supporting a physical 
invariant probability measure $\mu$, the time average \eqref{eq:avg} coincides with the ensemble expectation $\mathbb{E}_\mu(h) = \int h(\x)\,d\mu(\x)$.

\medskip

\textit{Definition 1 (Statistical Equilibrium):} Let $\mathcal{A} \subseteq \mathcal{M}$ be a compact invariant set supporting an ergodic invariant probability measure $\mu$ with basin of attraction $\mathcal{B}(\mathcal{A}) \subseteq \mathcal{M}$.  The expected state vector $\x_{\mathcal{A}} = \mathbb{E}_\mu(\x)$ is a \textit{statistical equilibrium} associated with $\mathcal{A}$ if the time average \eqref{eq:avg} exists and equals $\mathbb{E}_\mu(h)$ for every continuous observable $h(\x)$ and for almost every initial condition $\x_0 \in \mathcal{B}(\mathcal{A})$ (with respect to the induced volume measure on $\mathcal{M}$).

\medskip

Asymptotically stable operating points, limit cycles, chaotic attractors, and ergodic stationary stochastic processes all admit a well-defined statistical equilibrium.  However, as emphasized in \cite{kundur2004definition}, boundedness alone is insufficient for secure grid operation: system states must also remain inside the admissible operational security set $\mathcal{X} \subseteq \mathcal{M}$ (accounting for technical limits such as voltage, frequency, and thermal limits).

\medskip

\textit{Definition 2 (Statistical Stability):} A statistical equilibrium $\x_{\mathcal{A}}$ of \eqref{eq:dae} with $\mathcal{A} \subseteq \mathcal{X}$ is \textit{statistically stable} if all trajectories starting near $\mathcal{A}$ are positively Lagrange stable and $\mathcal{A}$ is asymptotically stable as a set---that is:
\begin{enumerate}[label=(\roman*)]
  \item for every $\epsilon > 0$, there exists $\delta > 0$ such that $\mathrm{dist}(\x(t_0), \mathcal{A}) < \delta$ implies $\mathrm{dist}(\x(t), \mathcal{A}) < \epsilon$ for all $t \ge t_0$; and
  \item there exists $\delta_0 > 0$ such that $\mathrm{dist}(\x(t_0), \mathcal{A}) < \delta_0$ implies $\lim_{t \to \infty} \mathrm{dist}(\x(t), \mathcal{A}) = 0$, ensuring $\langle h \rangle = \mathbb{E}_\mu(h)$ (and in particular $\langle \x \rangle = \x_{\mathcal{A}}$) for almost all perturbed trajectories.
\end{enumerate}

For the stochastic system \eqref{eq:sdae} with unbounded noise support, statistical stability holds if the state distribution converges weakly to a unique ergodic stationary measure $\mu$ from all consistent initial states in its domain of attraction \cite{khasminskii2012stochastic}, and the operational security constraint is satisfied with high probability, i.e., $\mu(\mathcal{X}) \ge 1 - \alpha$ for a prescribed risk tolerance $\alpha \ll 1$ (equivalently, the $(1-\alpha)$-credible region $\mathcal{A}_\alpha \subseteq \mathcal{X}$).

When $\mathcal{A} = \{\x_e\}$ is a singleton in \eqref{eq:dae}, Definition~2 reduces identically to classical asymptotic stability of $\x_e$ and recovers standard small-signal stability as a special case.

\subsection{Prigogine's Theorem on Entropy Production}
\label{sec:entropy}

The entropy balance of an open thermodynamic system is $dS/dt = d_eS/dt + \sigma$, where $d_eS/dt$ is the entropy flux exchanged with the environment and $\sigma \geq 0$ is the internal entropy production due to irreversible processes \cite{prigogine1967introduction}.  In an electric power network, the primary irreversible electrical process is Joule dissipation in resistive branches, yielding the entropy production rate:
\begin{equation}
  \label{eq:sigma}
  \sigma(\x, t) = \sum_{k \in \mathcal{L}} \frac{r_k}{\theta_k} \, |\bar{\imath}_k(\x, t)|^2 = \frac{P_{\rm losses}(\x, t)}{\theta_0},
\end{equation}
where $\mathcal{L}$ is the set of resistive branches; $r_k$, $\bar{\imath}_k$, and $\theta_k$ are the resistance, current phasor, and temperature of branch $k$; $P_{\rm losses}$ denotes total active power losses (with mechanical and control damping omitted here for simplicity); and $\theta_0$ is a representative uniform conductor temperature.  Under constant $\theta_0$, entropy production is directly proportional to active power losses.

Prigogine's theorem states that in the linear near-equilibrium regime under time-independent constraints, a stationary state minimizes entropy production \cite{prigogine1945moderation, prigogine1967introduction}.  Far from equilibrium, 
no general minimum principle holds \cite{glansdorff1971thermodynamic}.  Consequently, a statistically stable attractor does not necessarily minimize $\sigma$.  Nevertheless, its stationary expected entropy production $\sigma_{\mathcal{A}} = \mathbb{E}_\mu(\sigma) = \mathbb{E}_\mu(P_{\rm losses})/\theta_0$ serves as a macroscopic thermodynamic signature of the \ac{ness}.  When a disturbance perturbs the trajectory within $\mathcal{B}(\mathcal{A})$, the injected excess energy is dissipated through network losses and damping as the state relaxes back to $\mathcal{A}$, causing the running time-averaged losses to converge back to $\mathbb{E}_\mu(P_{\rm losses})$.  Expected active power losses thus provide a scalar macroscopic indicator of relaxation toward statistical equilibrium.

\section{Examples}
\label{sec:examples}

We illustrate the framework on three modified variants of the IEEE 14-bus benchmark system equipped with primary and secondary frequency control, simulated in Dome \cite{milano2013python}.  In Examples A and B, a three-phase fault at bus~4 at $t=10$~s, cleared after $40$~ms, tests the stability of the statistical equilibrium.

\subsection{Limit Cycle - Line Disconnection}
 
In this case, system load is increased by $20\%$  and line 2--4 is disconnected.  The \ac{pss} parameters are tuned such that the post-contingency equilibrium point $\x_e$ is Lyapunov unstable, yet trajectories remain Lagrange stable and settle onto a small-amplitude limit cycle \cite{milano2010power} whose oscillations are comparable in magnitude to ambient noise and remain well inside operational limits $\mathcal{X}$.

\begin{figure}[!htb]
  \centering
  \pairfig{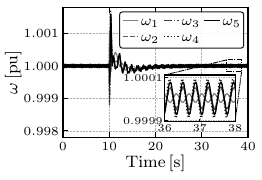}{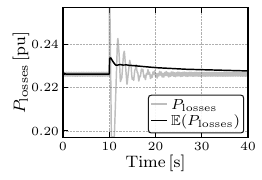}
  \caption{Limit cycle: (left) rotor speeds and (right) instantaneous active power losses and cumulative running average.}
  \label{fig:ieee14_limit_cycle}
  \vspace{-3mm}
\end{figure}

As shown in Fig.~\ref{fig:ieee14_limit_cycle}, following the fault at $t=10$~s, the rotor speeds return to the same limit cycle, confirming statistical stability under Definition~2.  The instantaneous active power losses spike during the fault and their cumulative running average $\mathbb{E}(P_{\rm losses})$ converges back to its pre-fault stationary baseline as the excess disturbance energy is dissipated.

\vspace{-3mm}

\subsection{Chaotic Behavior - Line Disconnection}
 
Under the same $20\%$ load increase and line 2--4 outage, retuning the \ac{pss} parameters drives the system into a regime with no Lyapunov-stable equilibrium, where trajectories settle onto a bounded, small-volume chaotic attractor inside $\mathcal{X}$.

\begin{figure}[!htb]
  \centering
  \pairfig{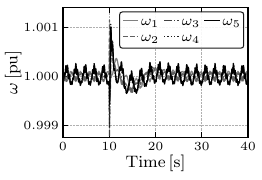}{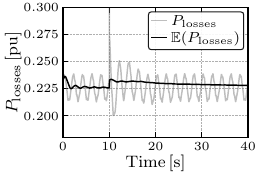}
  \caption{Chaotic behavior: (left) rotor speeds and (right) instantaneous active power losses and cumulative running average.}
  \label{fig:ieee14_chaotic}
  \vspace{-3mm}
\end{figure}

Figure~\ref{fig:ieee14_chaotic} shows that the system returns to the same chaotic attractor after the fault, confirming statistical stability.  Although instantaneous losses fluctuate aperiodically, their cumulative running average relaxes back to its stationary expectation once the fault energy is dissipated.

\subsection{Stochastic Fluctuations and Noise}

This example highlights how \ac{sssa} of the deterministic model \eqref{eq:dae} can misclassify the true stochastic system \eqref{eq:sdae} (modeled with zero-mean Ornstein--Uhlenbeck load fluctuations).

\begin{figure}[!htb]
  \centering
  \pairfig{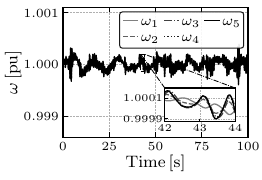}{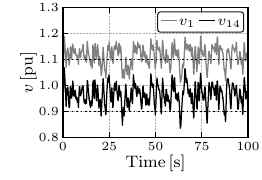}
  \caption{Stochastic loads: (left) rotor speeds of a statistically stable state and (right) bus voltages of a statistically unstable state.}
  \label{fig:ieee14_stochastic_loads}
  \vspace{-3mm}
\end{figure}

First, following \cite{liu2019impact}, we consider an open-loop unstable operating condition stabilized by a \ac{pss} with a $1 \times 10^{-5}$~pu input deadband.  Linearizing the deterministic model \eqref{eq:dae} around $\x_e$ ignores the \ac{pss} inside the deadband, yielding a complex-conjugate eigenvalue pair with positive real part (Lyapunov unstable).  In the full stochastic model \eqref{eq:sdae}, however, ambient load fluctuations continuously excite the \ac{pss} input beyond the deadband, keeping the controller active and maintaining a tightly bounded, statistically stable trajectory (Fig.~\ref{fig:ieee14_stochastic_loads}, left).

Second, the deadband is removed—rendering the deterministic equilibrium $\x_e$ Lyapunov stable—while the standard deviation of the stochastic loads is increased (Fig.~\ref{fig:ieee14_stochastic_loads}, right).  Although eigenvalues classify $\x_e$ as stable, they carry no information on fluctuation amplitudes: bus~1 and bus~14 voltages repeatedly breach the $[0.9, 1.1]$~pu operational limits, violating $\mu(\mathcal{X}) \ge 1-\alpha$ and rendering the system statistically unstable.

\section{Conclusions}
\label{sec:conclusion}

This letter formulates power system operation as a non-equilibrium steady state, linking entropy production to active power dissipation and generalizing stability via Lagrange boundedness and ergodic statistical equilibria.  In the spirit of Prigogine's thermodynamic framework, expected active power losses serve as a macroscopic indicator of post-disturbance relaxation toward statistical equilibrium.  Under this paradigm, systems exhibiting local small-signal instability remain operationally stable when trajectories settle onto low-amplitude limit cycles or chaotic attractors within security limits, whereas deterministically stable systems can become statistically unstable under large stochastic fluctuations.  By evaluating true nonlinear and stochastic trajectory behavior rather than relying solely on local fixed-point linearizations, this framework provides a rigorous foundation for stability assessment in modern grids.  Future work will investigate finite-time statistical stability metrics and large-deviation bounds in large-scale renewable-dominated networks.

\bibliographystyle{IEEEtran}
\bibliography{references}

\vfill

\end{document}